\documentclass[amsmath,amssymb,authoryear,round,
 aps, physrev,reprint,onecolumn, superscriptaddress]{revtex4-2}
\usepackage{isomath}
\newcommand{\mathsfbi}{\mathsfbfit}
\usepackage{esdiff}
\usepackage{amsmath}
\usepackage{amsfonts}
\usepackage{graphicx}
\usepackage[percent]{overpic} 
\graphicspath{{Images}}
\usepackage{subcaption}
\usepackage{hyperref}
\usepackage{xcolor}
\usepackage{booktabs}
\usepackage{multirow}
\usepackage{bigints}
\usepackage[capitalise]{cleveref}
\Crefname{section}{Section}{Sections}
\crefname{figure}{figure}{figures}
\crefname{table}{table}{tables}
\newcommand{\bvec}[1]{\mathbf{#1}}
\newcommand{\svec}[1]{\hat{\mathbf{#1}}}
\newcommand{\tvec}[1]{\tilde{\mathbf{#1}}}
\newcommand{\angular}{\boldsymbol{\Omega}^\infty}
\newcommand{\strain}{\mathsfbi{E}^\infty}
\newcommand{\avg}[1]{\left\langle #1 \right\rangle}

\newcommand{\bp}{p} 
\newcommand{\q}{q}
\newcommand{\R}{r}
\newcommand{\cross}{\wedge}
\newcommand{\hydrointeract}{{{\boldsymbol{\Omega}}}^h}
\renewcommand{\diffp}[2]{\partial_{#2} #1}
\usepackage{mathtools}  

\newcounter{savesecnumdepth}
 
\newcommand{\backsection}[2][\backsectionname]{\begingroup\par%
   \small%
   \setcounter{savesecnumdepth}{\value{secnumdepth}}%
   \setcounter{secnumdepth}{0}%
 \vskip6pt
  \noindent \textbf{#1.} #2\par%
  \setcounter{secnumdepth}{\value{savesecnumdepth}}%
     \endgroup}
     
\allowdisplaybreaks

\begin{document}

\title{The emergent dynamics of actively rotating particles in slow flow }
\author{Sara Drummond-Curtis}
\email{Email: sara.drummond-curtis.24@ucl.ac.uk}
\affiliation{ Department of Mathematics, University College London, London, WC1E 6BT, UK}
\author{Benjamin J. Walker}
\email{Email: benjamin.walker@ucl.ac.uk}
\affiliation{ Department of Mathematics, University College London, London, WC1E 6BT, UK}
\author{ Mohit P. Dalwadi}
\email{Email: mohit.dalwadi@maths.ox.ac.uk}
\affiliation{ Department of Mathematics, University College London, London, WC1E 6BT, UK}
\affiliation{ Mathematical Institute, University of Oxford, Oxford, OX2 6GG, UK}

\begin{abstract}
Active particles commonly move through fluid via a rapid, self-induced, periodic motion, such as the rotating helical flagella of many motile bacteria. Here, we investigate in generality the interaction between a slow viscous background flow and an active rigid body undergoing a periodic, but otherwise arbitrary, time-dependent rotation. By identifying and analysing the correct co-moving frame in which to take an average, we find that the coarse-grained slow orientation dynamics are in the class of possible passive particle behaviours, whose effective shape matrices are the period average of those under the appropriate rotation. As such, the averaged orientation dynamics universally fall into those of generalised Jeffery's equations in the same flow. Furthermore, our results show how and why activity can raise or lower the hydrodynamic symmetries of passive particles, unifying and generalising several recent studies that are restricted to specific geometric and dynamic scenarios due to their methodology.
\end{abstract}

\maketitle
\section{Introduction}
The dynamics of microscopic particles in flow are dominated by viscosity. Moreover, when flow lengthscales are significantly larger than particle scales, the background flow experienced by the particle is approximately linear. While the orientation dynamics of passive particles in such linear background flows are generally well understood, the behaviour of active particles is more complex. Many active particles,  including both biological and synthetic microswimmers, generate motion through rapid movements and thus interact nonlinearly with the background flow, for example synthetic microswimmers that are actuated by oscillating magnetic fields \citep{lauga_hydrodynamics_2009,ebbens_pursuit_2010,bechinger_active_2016}. It is therefore a fundamental problem in fluid mechanics to understand the general consequences of activity on the long-time dynamics of particles in slow background flows.

For passive particles in a linear background flow $\bvec{u}^\infty$, the dynamics can be fully determined by the mobility problem, which relates the particle geometry to its translational and angular velocities through hydrodynamic resistance tensors \citep{Kim_karilla_micro}. In particular, the orientation dynamics of a particle are determined via 
\begin{equation}\label{eq: general jeff eqn for rigid bodies}
    \dot{\bvec{x}} = \boldsymbol{\Omega}(\bvec{\bp}, \bvec{\q},\bvec{\R},\bvec{u}^\infty ; \mathcal{B})\cross \bvec{x}\quad \textrm{for} \quad \bvec{x} \in \{\bvec{\bp}, \, \bvec{\q},\, \bvec{\R}\},
\end{equation}
 which we refer to as generalised Jeffery's equations, in reference to the classical Jeffery's equations for ellipsoids \citep{jeffery_motion_1922}.  Here, $\{ \bvec{\bp},\, \bvec{\q},\, \bvec{\R}\}$  is a body-fixed orthonormal frame relative to the laboratory frame $\{ \bvec{e}_1,\, \bvec{e}_2,\, \bvec{e}_3\}$ such that $\bvec{\bp}\cross \bvec{\q} = \bvec{\R}$.   The angular velocity
$ \boldsymbol{\Omega} = \angular(\bvec{u}^\infty)  + \hydrointeract(\bvec{\bp}, \bvec{\q},\bvec{\R},\strain(\bvec{u}^\infty); \mathcal{B})$ 
 depends on both the constant angular velocity of the background flow, $\angular(\bvec{u}^\infty)$, and the hydrodynamic interactions between the rigid body and background flow, $\hydrointeract$. The latter depends on the body-fixed frame, the constant rate of strain of the background flow, $\strain(\bvec{u}^\infty)$, and the shape-dependent vector of parameters $\mathcal{B}$. The parameters  in $\mathcal{B}$ arise from the resistance tensors and allow the orientation dynamics to be classified based on the so-called hydrodynamic symmetries of the passive particle. In full generality, $\mathcal{B}$ has fifteen degrees of freedom \citep{bretherton_motion_1962}. However, symmetries of the rigid body can be exploited to reduce the number of free parameters. For example, the symmetries present in the special spheroidal case ensure the dynamics only depend on a single degree of freedom, the so-called Bretherton parameter \citep{jeffery_motion_1922, bretherton_motion_1962}.  Recently, \citet{moreau_stokes_2026} has completed the Jeffery--Bretherton--Ishimoto classification of hydrodynamic symmetries, demonstrating the wide range of possible orientation dynamics beyond the classical Jeffery orbits  of axisymmetric particles. 

In contrast, analysis of the orientation dynamics for active particles is confounded by their self-generated motion. As such motion is typically much faster than that of the background flow, the effects of activity are often assumed to average away without detailed consideration, replacing the active particle with a rigid body to which the above theory applies \citep{lauga_hydrodynamics_2009}. However, the nonlinearity of the overall motion with respect to particle shape and orientation suggests that such an \textit{a priori} average may not be the appropriate reduction of the dynamics. Further, recent work has shown that, for the specific scenarios of spheroids and helicoids undergoing simple fast rotations, rapidly yawing spheroids, and planar microswimmers, the emergent dynamics can be identified with those of an effective passive shape that is not, in general, the underlying shape of the active particle (spheroids and helicoids: \citet{dalwadi2024generalisedpt1,dalwadi_generalised_2024pt2}; yawing spheroids: \citet{dalwadi_rapidly_2025}; planar swimmers: \citet{walker_effects_2022,gaffney_canonical_2022}). However, the necessary analysis is technical and highly context specific. Nonetheless, the consistent identification of an effective passive body  suggests that this is a general feature of rapid, periodic activity, rather than a property of any particular rotation or body shape.  

We therefore seek to understand this problem in more generality. We no longer impose a specific rigid body or rotation, and instead consider a general, actively rotating particle in a linear background flow. By using a coordinate-free multiple-scale approach, we systematically  identify the long-time orientation dynamics with the  average angular velocity experienced by the body, in the appropriate frame (that we determine), over one period of the prescribed rotation. Moreover, we show that the averaged angular dynamics always take the form of  the generalised Jeffery's equations \cref{eq: general jeff eqn for rigid bodies},  but with different shape parameters to the underlying body in all but special cases. Our analysis is both general and constructive; we show how the effective dynamics can be calculated for any body and rotation, and how the hydrodynamic symmetry is identified. We then exemplify the effects of simple rotations and yawing on different hydrodynamic symmetry classes. For a wide range of particles, we find that constant rotations about a body-fixed axis add symmetry, whilst yawing removes symmetry, illustrating that rapid, periodic activity in flow is able to produce orientation dynamics fundamentally different from those of the underlying rigid body.

\section{Model setup}\label{sec: overview}
\begin{figure}[t]
    \centering
    \includegraphics[width=0.45\linewidth]{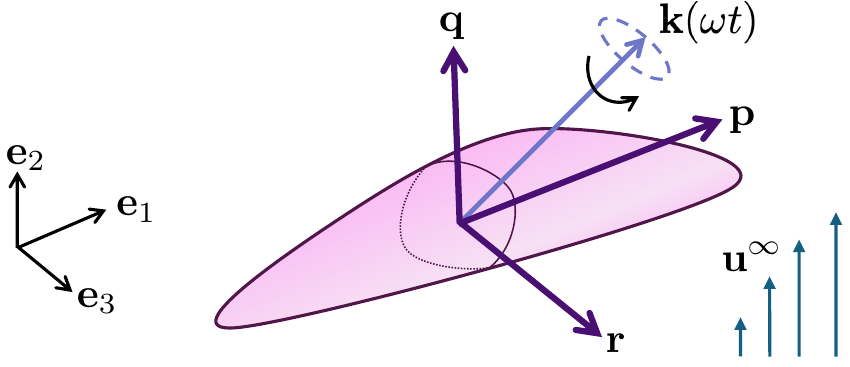}
    \caption{Schematic of the model setup with the body-frame basis $\{ \bvec{\bp},\, \bvec{\q},\, \bvec{\R}\}$ and the laboratory basis $\{ \bvec{e}_1,\, \bvec{e}_2,\, \bvec{e}_3\}$. The particle interacts with a linear background flow $\bvec{u}^\infty$ and induces motion by rotating about a time-dependent rotation axis $\bvec{k}(\omega t )$, where $\omega \gg 1$.}
    \label{fig: setup schematic}
\end{figure}

We consider the orientation dynamics of a three-dimensional rigid particle undergoing a  self-generated, time-dependent rotation in a viscous fluid with an imposed linear background flow, as illustrated in \cref{fig: setup schematic}. We work in dimensionless variables, scaling lengths with a characteristic body length and time with the corresponding advective timescale of the background flow. Due to the linearity of the Stokes equations, the full orientation dynamics are the superposition of those for a rigid particle in the linear flow, $\bvec{u}^\infty$ (\cref{eq: general jeff eqn for rigid bodies}), and an identical particle actively rotating in a quiescent fluid.

To describe the effect of self-generated rotation, we consider the body-fixed frame $\{\bvec{\bp},\,\bvec{\q},\,\bvec{\R}\}$ undergoing a general, periodic, time-dependent rotation in a quiescent fluid. We define the corresponding periodic rotation operator $\mathsfbi{R}(\omega t)$ such that
\begin{equation}\label{eq: rotation only def}
    \mathsfbi{M}(t) = \begin{bmatrix}
    \bvec{\bp}( t)&  \bvec{\q}( t) &  \bvec{\R}( t)
    \end{bmatrix} = \begin{bmatrix}
        \bvec{\bp}(0)&  \bvec{\q}(0) &  \bvec{\R}(0)
    \end{bmatrix}\mathsfbi{R}(\omega t),
\end{equation}
where $\mathsfbi{M}$ is the matrix of body-frame vectors written in the lab frame and $\omega\gg 1$ is the frequency of rotation. The ordering on the right-hand side of \cref{eq: rotation only def} differs from the more usual convention,   $\mathsfbi{M}(t) = \tilde{\mathsfbi{R}}(\omega t)\mathsfbi{M}(0)$, which suits rotations expressed in the lab frame. Because the self-generated rotations here are more naturally described in the body frame, we deliberately adopt the less-standard form  \eqref{eq: rotation only def}, which substantially simplifies the analysis that follows. As $\mathsfbi{R}(\omega t)$ represents a rotation, there exists a unique skew-symmetric operator $\mathsfbi{S}(\omega t)$  such that
\begin{equation}\label{eq: rotation only ode}
    \dot{\mathsfbi{R}}(\omega t) = \omega  \mathsfbi{R}(\omega t)\mathsfbi{S}(\omega t).
\end{equation}
We define the corresponding instantaneous angular velocity vector $\bvec{k}(\omega t)$ via $\mathsfbi{S}(\omega t) \mathbf{x} = \bvec{k}(\omega t)  \cross\mathbf{x}$, which depends implicitly on $\bvec{\bp},$ $\bvec{\q}$, $\bvec{\R}$. This formulation  encompasses the most general self-generated periodic rotation of a rigid body, beyond the special cases of previous works.   Combining \cref{eq: rotation only ode} with the passive formulation in \cref{eq: general jeff eqn for rigid bodies}, we obtain the full orientation dynamics for the matrix of body-frame vectors 
\begin{equation}\label{eq: emergent dynamics}
    \dot{\mathsfbi{M}} =  \omega \mathsfbi{M}\mathsfbi{S} + [\boldsymbol{\Omega}(\mathsfbi{M}, \bvec{u}^\infty; \mathcal{B)}]_\cross \mathsfbi{M},
\end{equation}
where $[\bvec{a}]_\cross$ denotes the skew-symmetric matrix such that $[\bvec{a}]_\cross \bvec{b} = \bvec{a} \cross \bvec{b}$ for all vectors $\bvec{b}$.
The dynamics in \cref{eq: emergent dynamics} correspond to the rapid rotation with a drift from the interaction between the background flow and the particle. Guided by the leading-order dynamics of the full system \cref{eq: emergent dynamics}, we factor out the prescribed time-dependent rotation via the decomposition  $\mathsfbi{M}(t) = \mathsfbi{N}(t)\mathsfbi{R}(\omega t)$,
and refer to $\mathsfbi{N}$ as the effective body frame. This decomposition is exact for any prescribed rotation and the resulting dynamics are 
\begin{equation}\label{eq: emergent dynamics N}
    \dot{\mathsfbi{N}} = [\boldsymbol{\Omega}(\mathsfbi{N}\mathsfbi{R}(\omega t), \bvec{u}^\infty; \mathcal{B})]_\cross \mathsfbi{N}.
\end{equation}
 Instantaneously,  \cref{eq: emergent dynamics N} describes a passive particle with the same hydrodynamic symmetry as the underlying body. However, the corresponding shape parameters, expressed in the effective frame $\mathsfbi{N}$, vary rapidly as  $\mathsfbi{R}(\omega t)$ reorients the body relative to the flow.

The interaction between rapid, self-generated periodic rotations and the slower background flow generally leads to non-trivial long-time dynamics. It can be tempting to average out or neglect the effect of the periodic rotation via a coarse-grained description. For example, one might be inclined to approximate \cref{eq: emergent dynamics N} via the activity-free reduction
\begin{equation}\label{eq: no rotation average}
    \dot{\mathsfbi{N}} = [\boldsymbol{\Omega}(\mathsfbi{N}, \bvec{u}^\infty; \mathcal{B})]_\cross \mathsfbi{N},
\end{equation}
seemingly exploiting the periodicity of $\mathsfbi{R}$ to neglect its fast-time variation. However, since $\mathsfbi{R}$ reorients the body relative to  $\mathsfbi{N}$, the dynamics of $\mathsfbi{N}$ evolve quickly with $\mathsfbi{R}$ (via \cref{eq: emergent dynamics N}). Hence,  $\avg{\boldsymbol{\Omega}(\mathsfbi{NR}(\omega t), \bvec{u}^\infty; \mathcal{B})} \neq \boldsymbol{\Omega}(\mathsfbi{N}, \bvec{u}^\infty; \mathcal{B})$ in general, where $\avg{\cdot}$ is the fast-time average, which we define formally later.  To determine the correct coarse-grained orientation dynamics, we perform a multiscale analysis of \cref{eq: emergent dynamics N} by exploiting the separation in timescales between the rapid self-generated motion and the slow background flow. 

\section{Systematically averaged dynamics}\label{sec: multi-scale analysis}
We analyse the emergent dynamics of the effective body-frame basis $\mathsfbi{N}$ (\cref{eq: emergent dynamics N}), in the limit of rapid rotation $\omega \gg 1$ via the method of multiple scales \citep{hinch_perturbation_1991}. This approach avoids much of the detailed calculation required in previous studies.  We introduce the fast timescale $T = \omega t$, referring to $t$ as the slow timescale, and treat $t$ and $T$ as independent so the time derivative is transformed via $\textrm{d}_{t} \mapsto \diffp{}{t} + \omega \diffp{}{T}.$ The extra freedom generated by this independence is removed later by imposing periodicity in the fast scale $T$. Rewriting the decomposition in terms of the multiple timescales,
$\mathsfbi{M}(t,T) = \mathsfbi{N}(t,T)\mathsfbi{R}(T)$,
 the nonlinear ODE system \cref{eq: emergent dynamics N} is transformed into the nonlinear PDE system
\begin{equation}\label{eq: gov eqn transformed deriv}
    \diffp{\mathsfbi{N}}{t} + \omega \diffp{\mathsfbi{N}}{T} =    [\boldsymbol{\Omega}(\mathsfbi{N}\mathsfbi{R},\bvec{u}^\infty; \mathcal{B})]_\cross \mathsfbi{N},
\end{equation}
omitting the explicit dependence on time for notational brevity. Next, we substitute the asymptotic expansion
$\mathsfbi{N}(t,T) \sim \mathsfbi{N}_0(t,T) + \omega^{-1}\mathsfbi{N}_1(t,T)$
 into the transformed equations \cref{eq: gov eqn transformed deriv} to obtain, at leading order ($O(\omega)$),
\begin{equation}\label{eq: O(w) equation}
    \diffp{\mathsfbi{N}_0}{T} = 0.
\end{equation}
The triviality of \cref{eq: O(w) equation} is a direct consequence of our pre-emptive transformation to the effective body frame. However, we emphasise that the effect of $\mathsfbi{R}$ is still present and plays an important role over the longer timescale, as we shall see. Given \cref{eq: O(w) equation}, the leading-order effective body-frame basis is independent of the fast timescale $T$,
\begin{equation}\label{eq: leading order dynamics}
    \mathsfbi{N}_0 = \begin{bmatrix}
        \svec{\bp}(t) & \svec{\q}(t) & \svec{\R}(t)
    \end{bmatrix}.
\end{equation}
Here, $\svec{\bp}(t)$, $\svec{\q}(t)$ and $\svec{\R}(t)$ are as-yet-unknown functions of the slow timescale $t$, and their derivation is the remaining goal of this section. To this end, we consider the next-order ($O(1)$) terms in \cref{eq: gov eqn transformed deriv}
\begin{equation}\label{eq: o(1) equation}
     \diffp{\mathsfbi{N}_0}{t}+ \diffp{\mathsfbi{N}_1}{T}  =[\boldsymbol{\Omega}(\mathsfbi{N}_0\mathsfbi{R},\bvec{u}^\infty; \mathcal{B})]_\cross \mathsfbi{N}_0. 
 \end{equation} 
To obtain the appropriate average,  we integrate \cref{eq: o(1) equation} over a period of the fast timescale $T$. Imposing the multiple-scales constraint that $\mathsfbi{N}_1$ is periodic in $T$ yields 
 \begin{equation}\label{eq: o(1) solution}
     \textrm{d}_t{\mathsfbi{N}_0} = [\avg{\boldsymbol{\Omega}(\mathsfbi{N}_0\mathsfbi{R},\bvec{u}^\infty; \mathcal{B})}]_\cross \mathsfbi{N}_0,
 \end{equation}
where $\avg{\cdot}$ denotes the average over one fast-time oscillation (assumed to have period $2\pi$, without loss of generality) via $\avg{\bvec{a}} = \int_0^{2\pi} \! \bvec{a}\, \text{d}T/2\pi.$
Defining the leading-order solution for the full body-frame basis as
\begin{equation}\label{eq: M0 definition}
    \mathsfbi{M}_0 =\begin{bmatrix}
     \bvec{\bp}_0&
\bvec{\q}_0&
        \bvec{\R}_0
    \end{bmatrix}= \mathsfbi{N}_0 \mathsfbi{R}(T) = \begin{bmatrix}
        \svec{\bp}(t) & \svec{\q}(t) & \svec{\R}(t)
    \end{bmatrix}\mathsfbi{R}(T),
\end{equation}
 the leading-order body-frame basis evolves via the nonlinear system 
\begin{equation}\label{eq: effective equations full}
  \diff{\svec{x}}{t} = \avg{\boldsymbol{\Omega}} \cross \svec{x} = \angular \cross \svec{x}+\avg{\hydrointeract} \cross \svec{x},\quad \text{for}\; \svec{x} \in \{\svec{\bp}, \svec{\q},\svec{\R}\},
\end{equation}
which takes the same form as \cref{eq: general jeff eqn for rigid bodies}. Here,  $\hydrointeract = \hydrointeract(\mathsfbi{M}_0(t,T), \bvec{u}^\infty;\mathcal{B})$ denotes the hydrodynamic interaction between the rapidly rotating body and the background flow, which depends on the fast timescale through $\mathsfbi{M}_0$. Therefore, the leading-order long-time orientation dynamics of a rapidly rotating rigid body are governed by its angular velocity averaged over one period of the rotation in the appropriately transformed frame. The dynamics using this correct average are different from those of \cref{eq: no rotation average}, the latter obtained under the assumption that the effect of fast activity can be ignored. 

\section{Identification with an effective passive particle}\label{sec: identification with rigid body}
The long-time dynamics of \cref{eq: effective equations full} hold for a general-shaped rigid body undergoing an arbitrary, rapid, time-dependent, periodic rotation in a linear background flow. We now demonstrate the class of behaviours \cref{eq: effective equations full} can exhibit by showing that the average of $\hydrointeract$ maps onto the form of the generalised Jeffery's equations (\cref{eq: general jeff eqn for rigid bodies}). To do this, we write the coordinate-free hydrodynamic interaction term for passive particles (equivalent to that of \citet{bretherton_motion_1962}) as
\begin{equation}\label{eq: passive hydro interaction full}
    \hydrointeract(\mathsfbi{M},\bvec{u}^\infty; \mathcal{B}) = \left[\strain: (\mathsfbi{M}\mathsfbi{G}_i(\mathcal{B})\mathsfbi{M}^T)\right]\, \mathsfbi{M}_i, 
\end{equation}
where $\strain: \mathsfbi{A} = \strain_{ij}\mathsfbi{A}_{ij}$ denotes a double contraction. Here, we have suppressed the dependence of $\strain$ on $\bvec{u}^\infty$ for brevity, $\mathsfbi{M}_i$ denotes column $i$ of $\mathsfbi{M}$, and the $\mathsfbi{G}_i(\mathcal{B})$ are constant, symmetric, traceless matrices that encode the particle geometry in the body frame. 

Retaining $T = \omega t$ from the multiple-scale analysis (\cref{sec: multi-scale analysis}), we substitute the decomposition $\mathsfbi{M} = \mathsfbi{N}\mathsfbi{R}(T)$  into \cref{eq: passive hydro interaction full}. Writing  column $i$  of $\mathsfbi{M}$ as $(\mathsfbi{N}\mathsfbi{R}(T))_i = \mathsfbi{N}_j {R}_{ji}(T)$, rearranging and swapping the dummy indices $(i,j) \mapsto (j,i)$, we deduce that the hydrodynamic interaction term for an active particle is
\begin{equation}\label{eq: active hydro interact full}
\hydrointeract = \left[\strain: (\mathsfbi{N} \mathsfbi{A}_i( \mathcal{B}, \mathsfbi{R}(T))\mathsfbi{N}^T)\right]\, \mathsfbi{N}_i, \quad \text{where} \quad \mathsfbi{A}_i = {R}_{ij}(T)\mathsfbi{R}(T) \mathsfbi{G}_j(\mathcal{B})\mathsfbi{R}(T)^T.
\end{equation}
The $\mathsfbi{A}_i$ are the shape matrices of the underlying body after a rotation by $\mathsfbi{R}(T)$ expressed in the original frame. Therefore, the instantaneous shape matrices vary on the fast timescale $T$.

Taking the average of \cref{eq: active hydro interact full} over a period of the rapid rotation, at leading order we obtain
\begin{equation}\label{eq: avg hydro interact full}
    \avg{\hydrointeract} = \left[\strain: (\mathsfbi{N}_0 \avg{\mathsfbi{A}_i(\mathcal{B}, \mathsfbi{R}(T))}\mathsfbi{N}_0^T)\right] \, \mathsfbi{N}_{0_i},
\end{equation}
noting that both $\strain$ and $\mathsfbi{N}_0$ are independent of the fast timescale. The average in \cref{eq: avg hydro interact full} combines the body shapes over every orientation experienced in a period of the rotation, yielding constant effective shape matrices 
$\widehat{\mathsfbi{G}}_i = \avg{\mathsfbi{A}_i}$.  Each $\avg{\mathsfbi{A}_i}$ in \cref{eq: avg hydro interact full} is an average of a linear combination of the conjugations of $\mathsfbi{G}_j$ by the rotation $\mathsfbi{R}(T)$. As each of these operations preserves symmetry and tracelessness, the dynamics of $\mathsfbi{N}_0$ remain in the class of hydrodynamic interactions of passive particles (\cref{eq: passive hydro interaction full}). However, whether every set of effective shape matrices $\widehat{\mathsfbi{G}}_i$ corresponds to a specific rigid body remains an open problem \citep{moreau_stokes_2026}, so one cannot always identify a specific passive particle to which the effective dynamics in \cref{eq: avg hydro interact full} correspond.

In practice, it is often easier to work with the hydrodynamic interactions written in terms of the body-frame vectors and body-shape parameters for each symmetry class, rather than averaging equations of the form  \cref{eq: avg hydro interact full} directly. We present the hydrodynamic interaction terms, $\hydrointeract$, for several common symmetry classes in \cref{tab: angular velocities}.  We now demonstrate specific implications of our general results for particular bodies and rotations.

\begin{table}
    \centering
   \begin{tabular}{ll}
    \toprule
    Symmetry group & Hydrodynamic interaction term,  $\hydrointeract$   \\

     \hline
     
    Spheroid & $- B(\strain:\bvec{\bp}\bvec{\R}\;\bvec{\q} - \strain:\bvec{\bp}\bvec{\q}\;\bvec{\R})$\\
    
    Ellipsoid & $ -B_1(\strain: \bvec{\q}\bvec{\R})\bvec{\bp}-B_2(\strain:\bvec{\bp}\bvec{\R})\bvec{\q}-B_3(\strain:\bvec{\bp}\bvec{\q})\bvec{\R}$\\
    
    Helicoid &$ - B(\strain:\bvec{\bp}\bvec{\R}\;\bvec{\q} - \strain:\bvec{\bp}\bvec{\q}\;\bvec{\R}) + C \strain\bvec{\bp} + (D-C)(\strain:\bvec{\bp\bp})\bvec{\bp}$ \\
    
   \multirow{2}{*}{Skew-symmetric} & $(D_1\, \strain:\bvec{\bp}\bvec{\bp}+D_2 \,\strain: \bvec{\q}\bvec{\q}-B_1 \,\strain: \bvec{\q}\bvec{\R})\bvec{\bp}$ \\
     & $+ \,(C_1\,\strain:\bvec{\bp}\bvec{\q}-B_2\strain:\bvec{\bp}\bvec{\R})\bvec{\q}+ (-B_3 \strain: \bvec{\bp}\bvec{\q} + C_2 \strain:\bvec{\bp}\bvec{\R})\bvec{\R}$ \\
    \bottomrule
    \end{tabular}
 
    \caption{Coordinate-free hydrodynamic interaction terms for example symmetry classes.}
    \label{tab: angular velocities}
\end{table}

\subsection{Fast rotations of a spheroid}\label{subsec: spheroid analysis}
The effective dynamics of spheroids undergoing constant rapid rotation and rapid yawing in a shear flow, as studied in \citet{dalwadi2024generalisedpt1,dalwadi_rapidly_2025}, are special cases of our analysis. For spheroids, the hydrodynamic interaction term  $\hydrointeract$ depends only on the Bretherton parameter $B$ through
\begin{equation}\label{eq: spheroid angular velocity}
    \hydrointeract =  - B (\strain: \bvec{\bp}\bvec{\R}\;\bvec{\q}-\strain: \bvec{\bp}\bvec{\q}\;\bvec{\R})=  B\, \bvec{\bp}\cross \strain\bvec{\bp}. 
\end{equation}
 To determine the effective dynamics, we consider the fast-time average of the hydrodynamic interaction term (\cref{eq: spheroid angular velocity}). Substituting $\bvec{\bp}_0$ into \cref{eq: spheroid angular velocity}, writing  $\bvec{\bp}_0\cross \strain\bvec{\bp}_0$ in terms of the slow-time basis $\{\svec{\bp},\,\svec{\q},\,\svec{\R}\}$, and using the cyclic property of the scalar triple product, we find
\begin{equation}
    \hydrointeract = B \left[\left((\svec{\bp}\cross \bvec{\bp}_0)^T \strain\bvec{\bp}_0 \right)\,
    \svec{\bp} + \left((\svec{\q}\cross \bvec{\bp}_0)^T \strain\bvec{\bp}_0 \right)\,
    \svec{\q}+ \left((\svec{\R}\cross \bvec{\bp}_0)^T \strain\bvec{\bp}_0 \right)\,
    \svec{\R}\right].
\end{equation}
Therefore, as only $\bvec{\bp}_0$ depends on the fast timescale $T$, taking the average over one period of the rapid rotation and exploiting the symmetry of $\strain$ yields the average angular velocity
\begin{equation}\label{eq: average angular spheroid}
    \avg{\boldsymbol{\Omega}} = \angular + B[\strain:(\svec{\bp}\cross\avg{\bvec{\bp}_0\bvec{p}_0})\,\svec{\bp}+ \strain:(\svec{\q}\cross\avg{\bvec{\bp}_0\bvec{p}_0})\,\svec{\q}+ \strain:(\svec{\R}\cross\avg{\bvec{\bp}_0\bvec{p}_0})\,\svec{\R}].
\end{equation}
Here and throughout, we write $\strain: \bvec{a}\bvec{b}= \strain: \bvec{a}\bvec{b}^T  = \bvec{b}^T\strain \bvec{a}$, suppressing the outer product for notational brevity. For a spheroid undergoing a general rotation, one might expect the effective dynamics to be informed by all aspects of the full rotational motion. However, the averaged angular velocity \cref{eq: average angular spheroid}, and the subsequent effective dynamics, depend only on $\avg{\bvec{\bp}_0\bvec{\bp}_0}$. This is a symmetric matrix in the body-frame basis and can be determined without additional knowledge of the long-time interactions with the flow. By orthogonally diagonalising $\avg{\bvec{\bp}_0\bvec{\bp}_0}$, we identify a new effective body-frame basis, $\{\tvec{\bp},\tvec{\q},\tvec{\R}\}$ such that 
\begin{equation}\label{eq: p0p0 diagonalisation}
    \avg{\bvec{\bp}_0\bvec{\bp}_0} = \lambda_1\tvec{\bp}\tvec{\bp} + \lambda_2\tvec{\q}\tvec{\q} + \lambda_3\tvec{\R}\tvec{\R}, \quad \text{with} \quad\begin{pmatrix}
        \tvec{\bp}& \tvec{\q} & \tvec{\R}
    \end{pmatrix} = \begin{pmatrix}
        \svec{\bp}& \svec{\q} & \svec{\R}
    \end{pmatrix} \mathsfbi{Q}.
\end{equation}
Here, the $\lambda_i$ are the eigenvalues and $\mathsfbi{Q}$ is the orthogonal eigenvector matrix of $\avg{\bvec{\bp}_0\bvec{\bp}_0}$.  We refer to $\{\tvec{\bp},\tvec{\q},\tvec{\R}\}$ as the natural basis for the effective dynamics, since we show below that we can identify the hydrodynamic symmetry group in this basis, with $\{\tvec{\bp},\tvec{\q},\tvec{\R}\}$  as its axes of symmetry. Substituting \cref{eq: p0p0 diagonalisation} into \cref{eq: average angular spheroid} and exploiting the symmetry of the background rate-of-strain tensor $\strain$, the appropriate average angular velocity for a spheroid undergoing any rapid rotation is
\begin{equation}\label{eq: avg angular spheroid final}
    \avg{\boldsymbol{\Omega}} = \angular + B\left[(\lambda_2-\lambda_3) \strain: \tvec{\R}\tvec{\q}\,\tvec{\bp}+ (\lambda_3-\lambda_1) \strain: \tvec{\R}\tvec{\bp}\,\tvec{\q} + (\lambda_1-\lambda_2) \strain: \tvec{\q}\tvec{\bp}\,\tvec{\R}\right]. 
\end{equation}

Comparing the average angular velocity for rapidly rotating spheroids in \cref{eq: avg angular spheroid final} to the functional forms for angular velocities of spheroids and ellipsoids in \cref{tab: angular velocities}, we can immediately identify an  effective passive body to which the dynamics correspond. In particular, this passive body may lose the symmetry of the underlying spheroid and instead be equivalent to an object with two orthogonal planes of symmetry, now with effective shape parameters
$\hat{B}_{1} = B(\lambda_3-\lambda_2),$ $\hat{B}_{2} = B(\lambda_1-\lambda_3),$ $\hat{B}_{3} = B(\lambda_2-\lambda_1).$

While the equations are equivalent to those in \cref{tab: angular velocities} for passive ellipsoids (a subcategory of objects with two orthogonal planes of symmetry), the parameters only correspond to an effective ellipsoid if     $0 =\hat{B}_{1} \hat{B}_{2}  \hat{B}_{3}  +  \hat{B}_{1}+ \hat{B}_{2}+  \hat{B}_{3}  = B^3 (\lambda_3-\lambda_2)(\lambda_1-\lambda_3)(\lambda_2-\lambda_1)$ \citep{bretherton_motion_1962}.
Therefore,  the effective shape with two orthogonal planes of symmetry is not an ellipsoid if the eigenvalues are distinct. Furthermore, objects with two orthogonal planes of symmetry, including ellipsoids, can exhibit chaos in the effective dynamics \citep{yarin_chaotic_1997,thorp_motion_2019,dalwadi_rapidly_2025}.

Instead, if there exists some axis $\tvec{\bp}$ about which $\avg{\bvec{\bp}_0\bvec{\bp}_0}$ is transversely isotropic, i.e. $\avg{\bvec{\bp}_0\bvec{\bp}_0} = \lambda_1\tvec{\bp}\tvec{\bp} + \lambda_2(\mathsfbi{I} - \tvec{\bp}\tvec{\bp})$,  then comparison with \cref{tab: angular velocities} shows that the long-time dynamics are equivalent to a passive spheroid with an effective Bretherton parameter $\hat{B} = B (\lambda_1-\lambda_2)$. 
 If $\lambda_2> \lambda_1$, an active prolate spheroid will behave like a passive oblate spheroid in a linear background flow and vice versa. 
 
As the equations for a body of revolution in a linear background flow are equivalent to those of a spheroid \citep{bretherton_motion_1962,brenner_stokes_1964}, the analysis in this section holds more widely for axisymmetric rigid bodies in general. For axisymmetric objects, we have extended beyond the specific cases of simple fast rotations and rapid yawing considered in \citet{dalwadi2024generalisedpt1, dalwadi_rapidly_2025}, showing that we can always determine an effective hydrodynamic symmetry class of a passive shape for any type of rapid self-generated periodic motion.  

\subsubsection{Two biologically motivated examples}\label{subsubsec: biology}
We now apply the general spheroid results to two biologically motivated examples. The first is the rotation driven by a flagellar bundle, as in species of bacteria, which we approximate as constant rotation about an axis fixed in the body frame (not necessarily aligned with the body-fixed director $\bvec{\bp}$). The second is the effect of a beating flagellum on the cell body of spermatozoa, which we approximate as rapid time-dependent yawing (incomplete but periodic rotation) of a spheroid about an axis perpendicular to the body-fixed director.

We first consider a constant rotation about a fixed body-frame axis $\bvec{k} = \cos \alpha \bvec{\bp} + \sin \alpha \bvec{\q}$, at an angle $\alpha$ from $\bvec{\bp}$. In the natural basis defined in \cref{eq: p0p0 diagonalisation}, the rotation matrix is
\begin{equation}\label{eq: constant rotation}
    \mathsfbi{Q}^T\mathsfbi{R}(T) = \begin{pmatrix}
        \cos \alpha & \sin \alpha  & 0 \\ -\sin\alpha\cos T&\cos\alpha\cos T & -  \sin T\\ -\sin \alpha \sin T & \cos \alpha\sin T& \cos T
    \end{pmatrix},\,\text{with} \, \mathsfbi{Q}=\begin{pmatrix}
        \cos \alpha & -\sin \alpha & 0 \\\sin\alpha& \cos \alpha &0\\0&0&1
    \end{pmatrix}.
\end{equation}
The necessary  average is diagonal: $\avg{\bvec{\bp}_0\bvec{\bp}_0} = \cos^2\alpha\tvec{\bp}\tvec{\bp} + \sin^2\alpha\tvec{\q}\tvec{\q}/2+ \sin^2\alpha\tvec{\R}\tvec{r}/2$. Therefore, the eigenvalues can be read off directly as 
$\lambda_1 = \cos^2\alpha$ and $\lambda_2 = \lambda_3 = (\sin^2\alpha)/2$, implying that the long-time dynamics in a linear background flow are equivalent to an effective spheroid  with an effective Bretherton parameter
    $ \hat{B} = B (\cos^2\alpha-\sin^2\alpha/2).$

Alternatively, for rapid yawing about the $\bvec{\q}$-axis with amplitude $A$, $\bvec{k} = A \cos T \bvec{\q}$ and the corresponding rotation matrix is
\begin{equation}\label{eq: rapid yawing}
     \mathsfbi{R}(T) = \begin{pmatrix}
        \cos(A\sin T) &0 &\sin (A\sin T)\\
        0&1&0\\
        -\sin(A\sin T) &0&\cos (A\sin T)
    \end{pmatrix}.
\end{equation}
The relevant average is $\avg{\bvec{\bp}_0\bvec{\bp}_0} = (1+J_0(2A))\tvec{\bp}\tvec{\bp}/2 + (1-J_0(2A))\tvec{\R}\tvec{\R}/2$, where $J_0$ is the zeroth-order Bessel function of the first kind. Now, $\lambda_1 =(1+J_0(2A))/2$, $\lambda_2 = 0$ and $\lambda_3 = (1-J_0(2A))/2$. This implies that the asymmetry  of the rotation dynamics breaks the underlying symmetry of the spheroid in general, so that it instead behaves like an effective rigid body with only two orthogonal planes of symmetry.  The effective shape parameters are
$\hat{B}_1 = B(1-J_0(2A))/2,$ $\hat{B}_2 = BJ_0(2A),$ $\hat{B}_3 = -B(1+J_0(2A))/2$, which agree with those of \citet{dalwadi_rapidly_2025} up to a cyclic relabelling of the body axes, with our $(\hat{B}_1,\hat{B}_2,\hat{B}_3)$ corresponding to their $(\hat{B}_3,\hat{B}_1,\hat{B}_2)$.

Applying our coordinate-free approach in these examples recovers the effective rigid bodies and parameters of \citet{dalwadi2024generalisedpt1,dalwadi_rapidly_2025} far more directly than the original, more intricate analyses.

\subsection{Fast rotations of other body shapes}
\begin{figure}[tbp]
    \centering
    \includegraphics[width=0.88\linewidth]{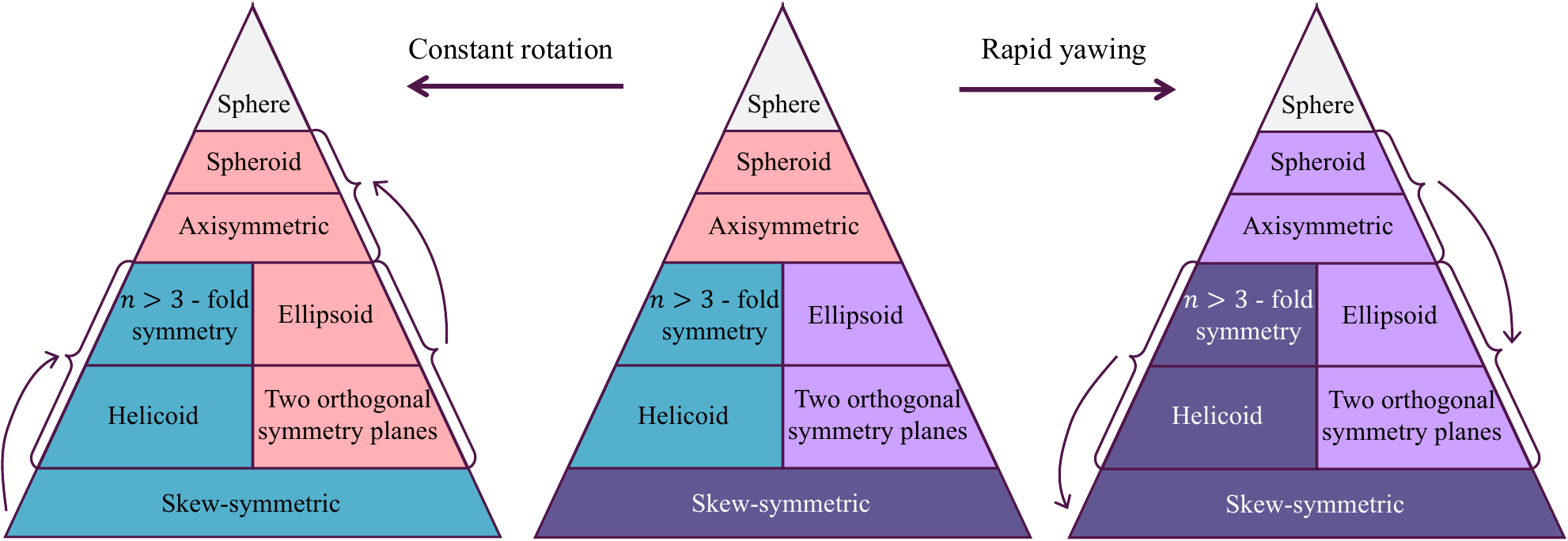}
    \caption{Identification of effective shapes for different symmetry classes undergoing constant rotation about a fixed axis and rapid yawing. From top to bottom, the hierarchy corresponds to decreasing degrees of hydrodynamic symmetry, and the colours correspond to  the class of overall rotational dynamics in a linear background flow. For instance, in the absence of fast rotation, spheroids and axisymmetric bodies follow the same class of rotational dynamics in flow. The arrows between classes indicate the gain/loss of symmetry when rapid rotation is considered.}
    \label{fig:rotation schematic}
\end{figure}

For the specific rotations introduced in \cref{subsubsec: biology},  we now extend beyond spheroids and use our general results to compute the average hydrodynamic interaction for the different hydrodynamic symmetries in \cref{tab: angular velocities}. In particular, we consider ellipsoids, helicoids and skew-symmetric  bodies (those with $\pi$-rotational symmetry about some axis). For these two rotations, in every case, an  effective symmetry class of a passive shape within these classes can be identified. Broadly, constant rapid rotation about a fixed axis tends to increase the symmetry of the effective shape compared to the rigid body considered. In contrast, the asymmetry of rapid yawing tends to decrease the underlying symmetry of the rigid body. A schematic outlining the result of the systematic averaging for these different symmetry classes is shown in \cref{fig:rotation schematic}.

While the specific hydrodynamic symmetry class and, hence, an effective passive body can often be readily identified, this is not always possible for more general rotations. Helicoids, which in this context possess a generalised notion of discrete rotational symmetry \citep{ishimoto_helicoidal_2020,moreau_stokes_2026}, illustrate this. Adopting the form of their interaction terms from \cref{tab: angular velocities} and computing the necessary average, we find that significant cancellation occurs. Despite the apparent complexity of the interactions, to determine the effective dynamics one only needs the averages   $\avg{\bvec{\bp}_0}$, $\avg{\bvec{\bp}_0\bvec{\bp}_0}$, $\avg{\bvec{\bp}_0\bvec{\bp}_0\bvec{\bp}_0}$. Therefore, only the rotation dynamics of the body-fixed director $\bvec{\bp}_0$ are required, allowing us to explore a wide range of rotations. For example, consider a helicoid with a body-fixed director that undergoes rapid rotation defined by
\begin{equation}\label{eq: counterexample rotation}
   \bvec{\bp}_0 = \cos(1-\cos2 T + \sin T)\svec{\bp}  +\sin(1-\cos2 T + \sin T)\svec{\R}.
\end{equation}
\pagebreak

After averaging over a period of the rapid rotation, the effective angular velocity in the natural basis  (\cref{eq: p0p0 diagonalisation}) is 
\begin{align}\label{eq: counterexample angular velocity}
    \avg{\boldsymbol{\Omega}} = \angular &+ \left(a_1 \strain:\tvec{\bp}\tvec{\q} + a_2\strain:\tvec{\bp}\tvec{\R} + a_3\strain:\tvec{\q}\tvec{\R}\right)\tvec{\bp} \notag\\
    &+
    \left( a_4 \strain:\tvec{\bp}\tvec{\bp} +a_5\strain:\tvec{\q}\tvec{\q} + a_6\strain:\tvec{\bp}\tvec{\R} + a_7\strain:\tvec{\q}\tvec{\R}\right)\tvec{\q} \notag\\
    & + \left(a_8\strain:\tvec{\bp}\tvec{\bp}  + a_9\strain:\tvec{\q}\tvec{\q}+ a_{10}\strain:\tvec{\bp}\tvec{\q} + a_{11}\strain:\tvec{\q}\tvec{\R}\right)\tvec{\R},
\end{align}
where $a_i = a_i(B,C,D)$, with $B$ the Bretherton parameter and $C$, $D$ chirality parameters. This is a special case of the full passive equations of  \cref{eq: general jeff eqn for rigid bodies}. However, as \cref{eq: counterexample angular velocity} does not coincide with any of the functional forms listed in \cref{tab: angular velocities}, we cannot readily identify an effective passive particle to which the orientation dynamics correspond. 
\begin{figure}[t]
    \centering
    \begin{subfigure}[b]{0.515\textwidth}
    \begin{overpic}[width = 0.95\textwidth, grid = false] {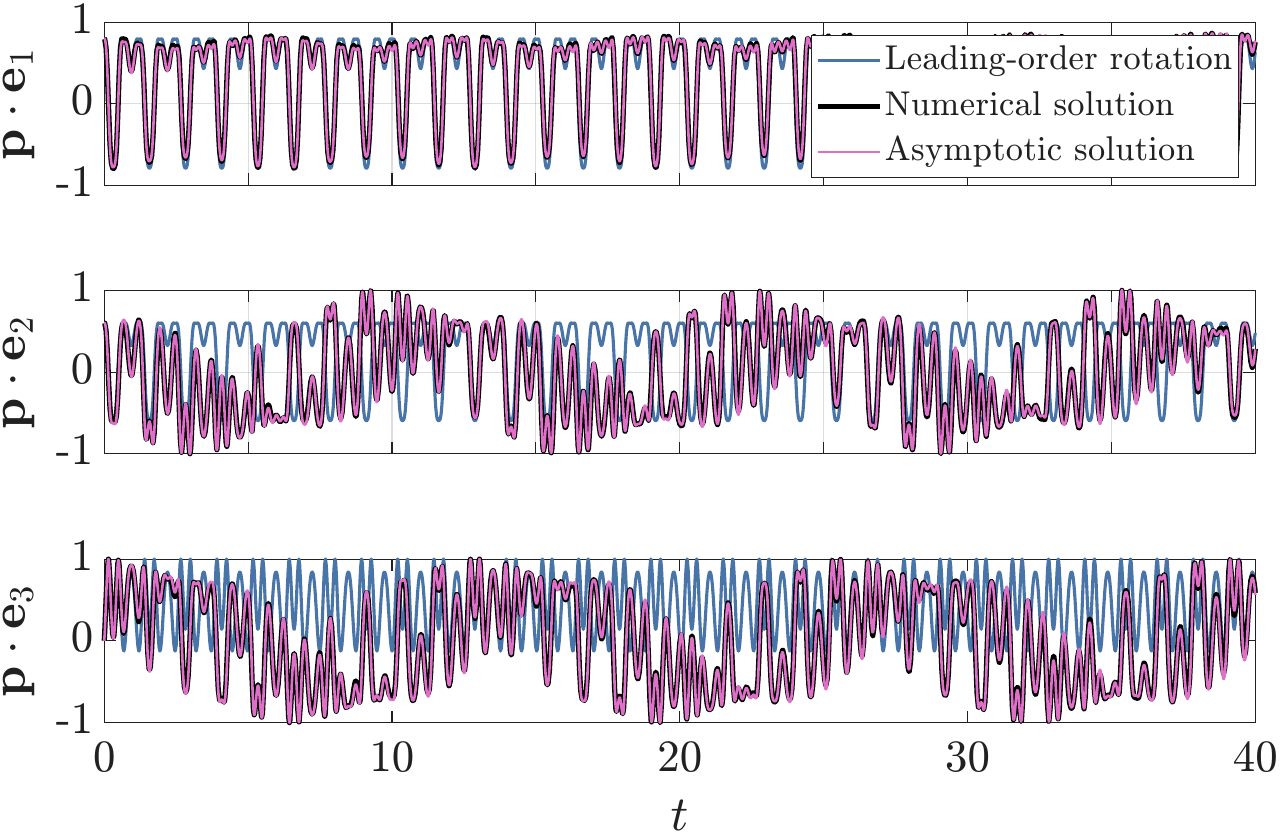}
    \put(-1.5,63){(a)}
    \end{overpic}
    \end{subfigure}
    \hfill
    \begin{subfigure}[b]{0.477\textwidth}
    \begin{overpic}[width = 0.95\textwidth, grid = false] {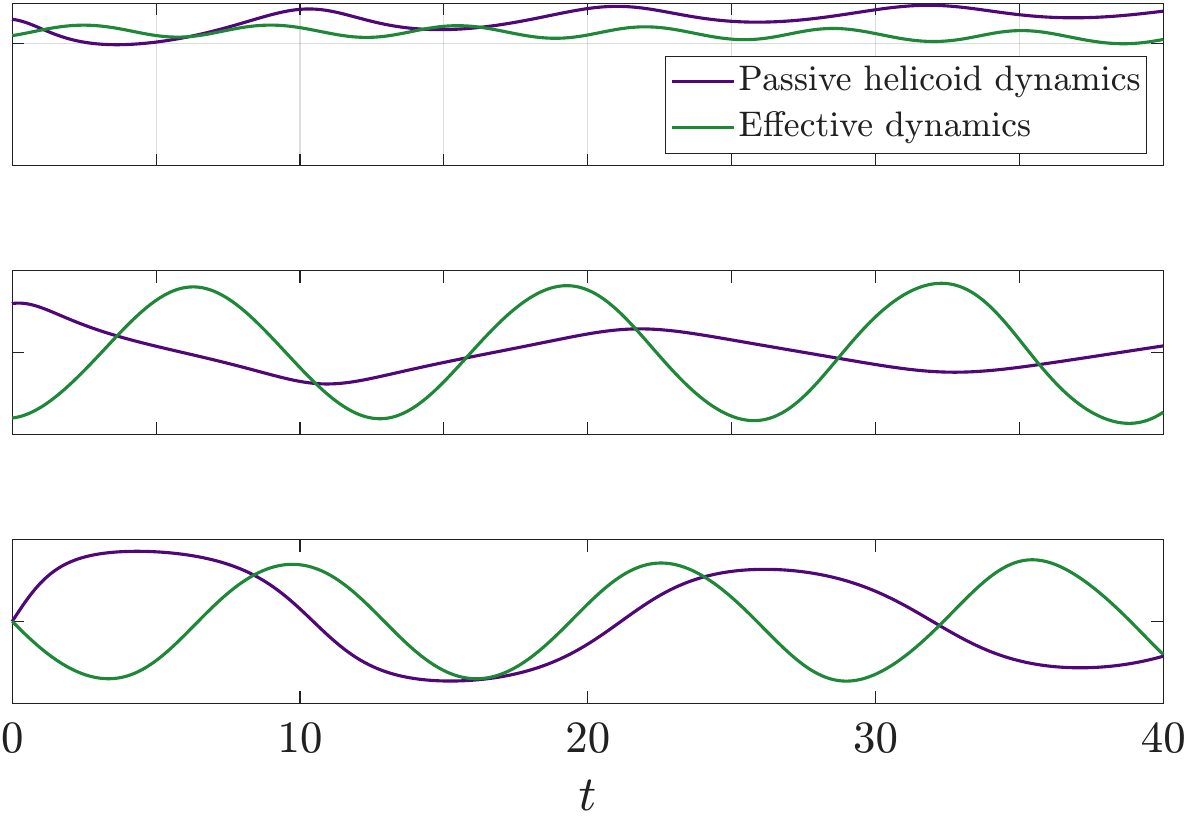}
     \put(-7,68){(b)}
    \end{overpic}
    \end{subfigure}
    
    \caption{ Numerical solutions of an active helicoid in a shear flow ($\bvec{u}^\infty = y \bvec{e}_3$). (a) The full body-fixed director $\bvec{\bp}$ dynamics \cref{eq: emergent dynamics} (solid black lines) in the lab-frame coordinates $\bvec{e}_1$, $\bvec{e}_2$, $\bvec{e}_3$. We compare with the leading-order rotation dynamics (solid blue lines) \cref{eq: counterexample rotation} and the  asymptotic solution (pink lines), which combines the leading-order dynamics \cref{eq: M0 definition} with the effective slow dynamics \cref{eq: effective equations full}. (b) Slow time evolution of a passive helicoid in a shear flow  (solid purple lines) compared with the effective slow dynamics in the natural basis ($\tvec{\bp}$) determined as a result of our systematic analysis (solid green lines). We use parameter values $B = 0.8$, $C= 0.2$, $D = 0.5$, $\omega =5$ and initial condition $\bvec{p} = (4/5,3/5,0)$.}
    \label{fig: numerics for counterexample}
\end{figure}

Simulating the dynamics in a shear flow, \cref{fig: numerics for counterexample}(a) shows that the full asymptotic solution (pink lines) closely follows the full numerical solution (solid black lines), even for relatively slow active rotations ($\omega = 5$). Additionally, \cref{fig: numerics for counterexample} shows that the long-time systematically averaged dynamics (solid green lines) are qualitatively different to the passive helicoid dynamics (solid purple lines). In particular, neither the leading-order rotation dynamics (solid blue lines) nor the passive helicoid dynamics capture the appropriate dynamics, demonstrating the necessity of systematically upscaling while accounting for hydrodynamic interactions to determine the long-time orientation dynamics. 

\section{Discussion}
We have systematically derived  effective (coarse-grained) generalised Jeffery's equations for a rapidly rotating particle in a linear background flow.
The specific hydrodynamic symmetries of the effective dynamics depend on the rotation; certain rotations can grant additional symmetries, while other rotations result in the loss of symmetry. 

Our results hold in generality, for all particle shapes undergoing a rapid, periodic, time-dependent rotation, subject to the validity of steady Stokes flow. Although we have focused on the specific symmetry classes in \cref{tab: angular velocities}, we emphasise that the general analysis of \cref{sec: multi-scale analysis} holds for any rapidly rotating rigid body, including those in the polyhedral symmetry classes identified by \citet{moreau_stokes_2026}. Therefore, our results can be used to efficiently optimise the motion of synthetic particles. Bypassing the full dynamics, which can be difficult to interpret due to the interaction between the rotation and the background flow, one could use the effective formulations derived in this study to target the desired orientation dynamics. This work shows that rapid, periodic rotation can map the effective dynamics of a given geometry into a different symmetry class, potentially giving access to subsequent dynamics that are difficult to achieve through geometry alone.

This work could form the basis of a future study of general shape-deforming particles. For a planar swimmer, \citet{gaffney_canonical_2022} demonstrated that an effective passive particle could be identified for the long-time orientation dynamics. It would be interesting to investigate if a similar result might hold in three dimensions and to extend the conclusions of this study to general self-induced motion.  

In summary, we have shown that the long-time effect of rapid time-dependent rotation on a particle in a linear background flow is that the dynamics map onto generalised Jeffery's equations for passive particles, with effective shape parameters that depend sensitively on the rotation and the true body shape. While activity can qualitatively change the hydrodynamic symmetry class and the associated long-time dynamics of particles, the resulting coarse-grained dynamics remain in the broad class of generalised Jeffery's equations for passive particles. This provides a framework for understanding and designing active particles in slow flows. 

\backsection[Declaration of interests]{The authors report no conflict of interest.}

\bibliography{references}

@article{bretherton_motion_1962,
    title = {The motion of rigid particles in a shear flow at low {Reynolds} number},
    copyright = {https://www.cambridge.org/core/terms},
    issn = {0022-1120, 1469-7645},
    url = {https://www.cambridge.org/core/product/identifier/S002211206200124X/type/journal_article},
    doi = {10.1017/S002211206200124X},
    language = {en},
    urldate = {2025-10-08},
    journal = {J. Fluid Mech.},
    author = {Bretherton, F P},
    month = oct,
    year = {1962},
    volume = {14},
    pages = {284--304},
   number = {2},
}

@book{Kim_karilla_micro,
author = {Kim, S and Karrila, SJ},
title = {Microhydrodynamics},
isbn = {9781483161242},
language = {eng},
publisher = {Butterworth-Heinemann},
url = {https://www.sciencedirect.com/science/book/9780750691734},
year = {1991},
}

@article{brenner_stokes_1964,
    title = {The {Stokes} resistance of an arbitrary particle—{III}},
    volume = {19},
    issn = {00092509},
    url = {https://linkinghub.elsevier.com/retrieve/pii/0009250964850521},
    doi = {10.1016/0009-2509(64)85052-1},
    language = {en},
    number = {9},
    urldate = {2026-04-21},
    journal = {Chem. Eng. Sci.},
    author = {Brenner, H},
    month = sep,
    year = {1964},
    pages = {631--651},
}

@article{dalwadi_generalised_2024pt2,
    title = {Generalised {Jeffery}'s equations for rapidly spinning particles. {Part} 2. {Helicoidal} objects with chirality},
    author = {Dalwadi, MP and Moreau, C and Gaffney, EA and Walker, BJ and Ishimoto, K},
    journal = {J. Fluid Mech.},
    volume = {979},
    issn = {0022-1120, 1469-7645},
    url = {https://www.cambridge.org/core/product/identifier/S0022112023009242/type/journal_article},
    doi = {10.1017/jfm.2023.924},
    language = {en},
    urldate = {2025-11-17},
    month = jan,
    year = {2024},
    pages = {A2},
}

@article{dalwadi2024generalisedpt1,
  title={Generalised {Jeffery}'s equations for rapidly spinning particles. {Part} 1. {Spheroids}},
  author={Dalwadi, MP and Moreau, C and Gaffney, EA and Ishimoto, K and Walker, BJ},
  journal={J. Fluid Mech.},
  volume={979},
  pages={A1},
  year={2024},
  publisher={Cambridge University Press}
}

@article{dalwadi_rapidly_2025,
    title = {Rapidly yawing spheroids in viscous shear flow: emergent loss of symmetry},
    volume = {1009},
    issn = {0022-1120, 1469-7645},
    shorttitle = {Rapidly yawing spheroids in viscous shear flow},
    url = {https://www.cambridge.org/core/product/identifier/S0022112025002174/type/journal_article},
    doi = {10.1017/jfm.2025.217},
    language = {en},
    urldate = {2025-11-17},
    journal = {J. Fluid Mech.},
    author = {Dalwadi, MP},
    month = apr,
    year = {2025},
    pages = {A27},
}

@article{jeffery_motion_1922,
  title={The motion of ellipsoidal particles immersed in a viscous fluid},
  author={Jeffery, GB},
  journal={Proc R Soc A},
  volume={102},
  number={715},
  year={1922},
  publisher={The Royal Society, London}
}

@article{ishimoto_helicoidal_2020,
    title = {Helicoidal particles and swimmers in a flow at low {Reynolds} number},
    volume = {892},
    copyright = {http://creativecommons.org/licenses/by/4.0/},
    issn = {0022-1120, 1469-7645},
    url = {https://www.cambridge.org/core/product/identifier/S0022112020001421/type/journal_article},
    doi = {10.1017/jfm.2020.142},
    language = {en},
    urldate = {2026-02-25},
    journal = {J. Fluid Mech.},
    author = {Ishimoto, K},
    month = jun,
    year = {2020},
}

@article{walker_effects_2022,
    title = {Effects of rapid yawing on simple swimmer models and planar {Jeffery}'s orbits},
    volume = {7},
    issn = {2469-990X},
    url = {https://link.aps.org/doi/10.1103/PhysRevFluids.7.023101},
    doi = {10.1103/PhysRevFluids.7.023101},
    language = {en},
    number = {2},
    urldate = {2025-11-17},
    journal = {Phys. Rev. Fluids},
    author = {Walker, BJ and Ishimoto, K and Gaffney, EA and Moreau, C and Dalwadi, MP},
    month = feb,
    year = {2022},
    pages = {023101},
}

@article{lauga_hydrodynamics_2009,
    title = {The hydrodynamics of swimming microorganisms},
    volume = {72},
    issn = {0034-4885, 1361-6633},
    url = {https://iopscience.iop.org/article/10.1088/0034-4885/72/9/096601},
    doi = {10.1088/0034-4885/72/9/096601},
    language = {en},
    urldate = {2026-02-24},
    journal = {Rep. Prog. Phys.},
    author = {Lauga, E and Powers, TR},
    month = sep,
    year = {2009},
}

@article{thorp_motion_2019,
    title = {Motion of a non-axisymmetric particle in viscous shear flow},
    copyright = {https://www.cambridge.org/core/terms},
    issn = {0022-1120, 1469-7645},
    url = {https://www.cambridge.org/core/product/identifier/S0022112019003677/type/journal_article},
    doi = {10.1017/jfm.2019.367},
    language = {en},
    urldate = {2026-02-24},
    journal = {J. Fluid Mech.},
    author = {Thorp, IR and Lister, JR},
    month = aug,
    year = {2019},
   volume = {872},
}

@article{yarin_chaotic_1997,
    title = {Chaotic rotation of triaxial ellipsoids in simple shear flow},
    volume = {340},
    copyright = {https://www.cambridge.org/core/terms},
    issn = {0022-1120, 1469-7645},
    url = {https://www.cambridge.org/core/product/identifier/S0022112097005260/type/journal_article},
    doi = {10.1017/S0022112097005260},
    language = {en},
    urldate = {2026-07-09},
    journal = {J. Fluid Mech.},
    author = {Yarin, AL and Gottlieb, O and Roisman, IV},
    month = jun,
    year = {1997},
    pages = {83--100},
}

@article{gaffney_canonical_2022,
    title = {Canonical orbits for rapidly deforming planar microswimmers in shear flow},
    volume = {7},
    issn = {2469-990X},
    url = {https://link.aps.org/doi/10.1103/PhysRevFluids.7.L022101},
    doi = {10.1103/PhysRevFluids.7.L022101},
    language = {en},
    number = {2},
    urldate = {2025-11-17},
    journal = {Phys. Rev. Fluids},
    author = {Gaffney, EA and Dalwadi, MP and Moreau, C and Ishimoto, K and Walker, BJ},
    month = feb,
    year = {2022},
    pages = {L022101},
}

@book{hinch_perturbation_1991,
    edition = {1},
    title = {Perturbation {Methods}},
    copyright = {https://www.cambridge.org/core/terms},
    isbn = {978-0-521-37310-4 978-0-521-37897-0 978-1-139-17218-9},
    url = {https://www.cambridge.org/core/product/identifier/9781139172189/type/book},
    doi = {10.1017/CBO9781139172189},
    urldate = {2026-08-06},
    publisher = {Cambridge University Press},
    author = {Hinch, E J},
    month = oct,
    year = {1991},
    doi = {10.1017/CBO9781139172189},
}

@article{ebbens_pursuit_2010,
    title = {In pursuit of propulsion at the nanoscale},
    volume = {6},
    issn = {1744-683X, 1744-6848},
    url = {https://pubs.rsc.org/sm/article/6/4/726-738/319161},
    doi = {10.1039/b918598d},
    language = {en},
    number = {4},
    urldate = {2026-08-12},
    journal = {Soft Matter},
    author = {Ebbens, SJ and Howse, JR},
    year = {2010},
    pages = {726},
}

@article{bechinger_active_2016,
    title = {Active Particles in Complex and Crowded Environments},
    volume = {88},
    copyright = {http://link.aps.org/licenses/aps-default-license},
    issn = {0034-6861, 1539-0756},
    url = {https://link.aps.org/doi/10.1103/RevModPhys.88.045006},
    doi = {10.1103/RevModPhys.88.045006},
    language = {en},
    number = {4},
    urldate = {2026-08-12},
    journal = {Rev. Mod. Phys.},
    author = {Bechinger, C and Di Leonardo, R and Löwen, H and Reichhardt, C and Volpe, G and Volpe, G},
    month = nov,
    year = {2016},
    pages = {045006},
}

@misc{moreau_stokes_2026,
    title = {The {Stokes} resistance of an arbitrary particle: a classification of hydrodynamic symmetries},
    shorttitle = {The {Stokes} resistance of an arbitrary particle},
    url = {http://arxiv.org/abs/2608.23907},
    doi = {10.48550/arXiv.2608.23907},
    language = {en},
    urldate = {2026-09-08},
    publisher = {arXiv},
    author = {Moreau, C},
    month = aug,
    year = {2026},
    note = {{arXiv}:2608.23907},
}
\end{document}